\documentclass[twocolumn]{aastex701}
\newcommand{\TW}{1{,}000}
\newcommand{\NthW}{37}
\newcommand{\NW}{96}
\newcommand{\NWz}{36}
\newcommand{\Nbig}{56}
\newcommand{\SaW}{5}
\newcommand{\DaWz}{85}
\newcommand{\DqWzMax}{0.4}
\newcommand{\TideRate}{0.8}
\newcommand{\QloW}{39}
\newcommand{\QhiW}{92}
\newcommand{\IlowW}{3 to 10}
\newcommand{\TC}{100}
\newcommand{\Nsd}{748}
\newcommand{\NSF}{12}
\newcommand{\TD}{1{,}000}
\newcommand{\QloSF}{39}
\newcommand{\QhiSF}{46}
\newcommand{\IloSF}{25}
\newcommand{\IhiSF}{34}
\newcommand{\RgLe}{0.9}
\newcommand{\InLo}{6.9}
\newcommand{\InHi}{26}
\newcommand{\GaL}{35}
\newcommand{\GbL}{16}
\newcommand{\GcL}{2.2}
\newcommand{\GaH}{9.7}
\newcommand{\GbH}{2.8}
\newcommand{\GcH}{0.5}
\newcommand{\NineLo}{0.005}
\newcommand{\NineHi}{3.2}
\newcommand{\RgW}{30}
\newcommand{\ThreeLo}{0.005}
\newcommand{\ThreeHi}{0.02}
\newcommand{\GcM}{8.7}
\newcommand{\Nhi}{32}
\newcommand{\NthT}{2}
\newcommand{\NT}{24}
\newcommand{\NdW}{25}
\newcommand{\PrevText}{The figures also show Y019, another distant object of the survey, which is still under evaluation and will be presented in a separate paper.}
\newcommand{\AbsNep}{Nine of the 17 known objects with $a>150$~au and $q>44$~au are beyond the reach of the tide at their present $a$. Three of them, Sedna, 2012~VP$_{113}$ and 2023~KQ$_{14}$, are also out of reach of Neptune, which changes their $a$ by less than 0.03\% in 100~Myr, and probably need another cause. The other six are hard to explain in this way, but not excluded.}
\newcommand{\GalText}{The orbit is therefore compatible with the history proposed for 2013~SY$_{99}$ \citep{bannister2017}: an object of the scattered disk, moved to a wide orbit by Neptune, whose perihelion was then raised by the Galaxy and by passing stars. The weak point is the inclination. Copies with a perihelion below 40~au were typically inclined by \IlowW{} degrees, and only 11\% of the known scattered objects ($50<a<150$~au, $33<q<40$~au) have $i<6\arcdeg$. The integrations show that this history is possible, not that it is the likely one, but no undiscovered planet is needed.}
\newcommand{\NepText}{At $q=44$~au the semimajor axis of a test orbit covers a range of \GcL{}\% in \TC{}~Myr if $a=300$~au, \GbL{}\% if $a=500$~au and \GaL{}\% if $a=1000$~au; at $q=50$~au the values are \GcH{}, \GbH{} and \GaH{}\%. The same kick in energy changes a larger orbit more, and the resonances with Neptune overlap over a wider region \citep{batygin2021}. The known objects follow the same trend. The nine beyond the tidal limit cover \NineLo{} to \NineHi{}\%, and the others \InLo{} to \InHi{}\%, except Leleakuhonua with \RgLe{}\%. GCT0737 covers \RgW{}\%.

For Sedna, 2012~VP$_{113}$ and 2023~KQ$_{14}$ this path is closed. At their present $a$ the tide can have raised their perihelia in 4.5~Gyr only from 61, 76 and 62~au, where Neptune is already ineffective: it now changes their $a$ by \ThreeLo{} to \ThreeHi{}\% in 100~Myr, while the tide would need an $a$ larger by two thirds or more. Something stronger or different probably raised them, such as the stars of the cluster in which the Sun formed or an undiscovered planet. For the other six I cannot exclude the path. Their perihelia, now between 44 and 49~au, could have started from 41 to 43~au, where Neptune still changes $a$ by \GcM{}\% in 100~Myr at 300~au, so the orbit can shrink while the perihelion rises. Passing stars, which Equation~(\ref{eq:lim}) leaves out, also help, and the two smallest orbits may come from high-order resonances with Neptune \citep{gomes2005}.}
\newcommand{\ConcText}{The Galactic tide is raising the perihelion of GCT0737 now, and with passing stars it can have brought the object from the scattered disk. The reach of the tide ends near 360~au for $q=44$~au and 500~au for $q=50$~au, and the effect of Neptune also falls quickly at smaller $a$ and larger $q$. Sedna, 2012~VP$_{113}$ and 2023~KQ$_{14}$ are outside both. These three, and perhaps some of the other six beyond the tidal limit, are where to look for traces of the early solar system or of an undiscovered planet, more than in the widest orbits.

The limit takes the tide as constant for 4.5~Gyr and leaves out passing stars, the integrations of the known objects do not include the errors of their orbits, and the objects come from surveys with different biases, so their numbers are not true proportions. New positions of GCT0737 at another opposition would reduce the range of its semimajor axis. \PrevText{}}

\begin{document}
\title{GCT0737, a Nearly Coplanar Trans-Neptunian Object with $a\approx1100$ au, and the Reach of the Galactic Tide}
\author[0009-0002-5933-3806]{Gioele Cerati}
\affiliation{Independent researcher, Italy}
\email{gioele@cerati.org}

\begin{abstract}
I report GCT0737, a trans-Neptunian object found in public Subaru images of 2017, 2019 and 2020. Its semimajor axis is about 1,100~au (850 to 1,700~au), its perihelion distance $q=44.3\pm0.3$~au and its inclination $2\fdg4$, the lowest of the known objects with $a>250$~au seen at two or more oppositions. I use it to ask how far the Galactic tide and Neptune can change distant orbits. At constant $a$, the tide can have raised a perihelion from 38 to 44~au in the age of the solar system only if $a>360$~au. GCT0737 is well inside this region: followed \TW{}~Myr into the past with the tide and passing stars, \NthW{} of \NW{} copies of its orbit had perihelia below 38~au, and none of \NWz{} with the planets alone. \AbsNep{}
\end{abstract}


\section{Introduction}

Trans-Neptunian objects with perihelia well beyond Neptune are out of reach of the encounters that scatter the rest of the distant population, so something must have raised their perihelia \citep{gladman2002}. Resonances with Neptune can do it \citep{gomes2005}, and at very large semimajor axes so can the tide of the Galaxy and passing stars \citep{heisler1986,duncan1987,bannister2017}. Where these fail, the proposals are a star cluster around the young Sun \citep{morbidelli2004,brasser2006} or an undiscovered planet \citep{trujillo2014,batygin2016}. I describe GCT0737, a new and extreme object of the second kind, and use it to ask how far the influence of the Galaxy and of Neptune extends, and which objects are beyond both.

\section{GCT0737}

\begin{figure*}[t]
\centering\includegraphics[width=\textwidth]{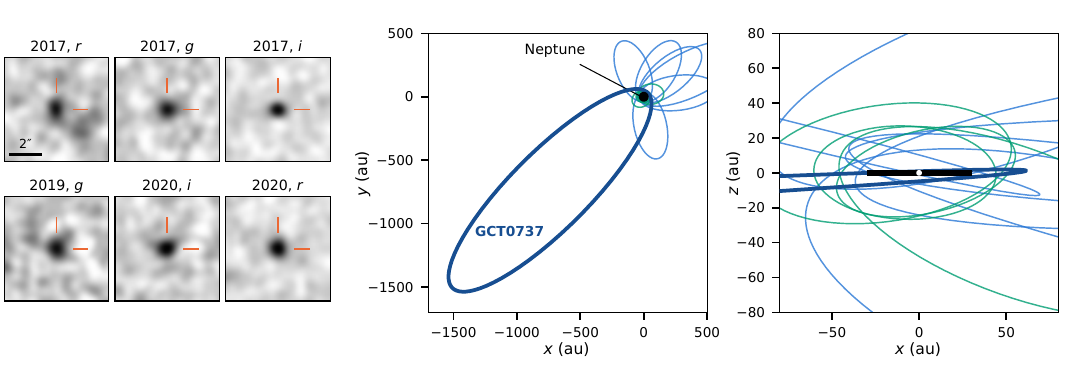}
\caption{Left: GCT0737 in single Subaru/HSC exposures of three years, smoothed. Center and right: its orbit (thick line) from the north ecliptic pole and from the side near the planets, with those of the other survey objects of Table~\ref{tab:obj} except GCT0515 (blue, $a>250$~au; green, $a<150$~au). The black disk and bar mark the orbit of Neptune.}\label{fig:cut}
\end{figure*}

I found GCT0737 during my survey of public archival images \citep{cerati2026survey}, in exposures taken with Hyper Suprime-Cam (HSC) for the Wide layer of the Subaru strategic survey. The search pairs the detections of each night and joins the pairs of different nights with a two-body orbit; its code shares the orbit fit of OrbitSift \citep{cerati2026orbitsift}. Ten detections on six nights of 2017 gave a first orbit, which led to seven more on two nights of 2019 and six on three nights of 2020 (Figure~\ref{fig:cut}). The places in the 2020 images were predicted before they were opened. Of 28 exposures that can be read at the predicted places, 26 show the object; the best of 1,000 sets of displaced places has 3. The places are empty in images of other dates, except one with a faint source $0\farcs8$ away that does not affect the orbit.

All 23 positions fit one orbit with an rms of $0\farcs04$ (Table~\ref{tab:obj}). The formal error of $a$ is \SaW{}~au, but fits without some of the years give values between about 850 and 1,700~au, and I use this wider range. The perihelion distance is the same within 0.3~au in all of them. The absolute magnitude, 7.4, gives a diameter of 115 to 200~km for albedos of 0.15 to 0.05.

Its inclination is the lowest among the \Nbig{} objects with $a>250$~au and two or more oppositions in the file of distant objects of the Minor Planet Center (MPC) of 2026 December 28. The next is 2013~SY$_{99}$ \citep{bannister2017}, with $a=740$~au, $q=49.9$~au and $i=4\fdg2$. The orbit is also one of the largest: the aphelion is near 2,100~au, and only 0.25\% of the 36,000~yr period is spent within 60~au, where an object of this size can be seen in deep images. For each such object in view there should be about 400 farther out (270 to 800 for the range of $a$). One detection says nothing precise about the total, but GCT0737 is unlikely to be alone.

\section{Objects and integrations}\label{sec:int}

I compare GCT0737 with the known objects of the MPC file seen at two or more oppositions, and with eleven others first reported by my survey: those with $a>250$~au and $q>30$~au, and those with $50<a<250$~au and $q>44$~au (Table~\ref{tab:obj}). All elements are barycentric.

\begin{deluxetable}{lcccccc}
\tabletypesize{\footnotesize}
\setlength{\tabcolsep}{3pt}
\tablecaption{Survey objects used here\label{tab:obj}}
\tablehead{\colhead{Object} & \colhead{$a$} & \colhead{$q$} & \colhead{$i$} & \colhead{$H$} & \colhead{Nights} & \colhead{Arc} \\ \colhead{} & \colhead{(au)} & \colhead{(au)} & \colhead{(deg)} & \colhead{} & \colhead{} & \colhead{(yr)}}
\startdata
GCT0737 & 1,090\tablenotemark{a} & 44.32 & 2.4 & 7.4 & 11 & 3.4\\
GCT0714 & 463$\pm$1 & 38.69 & 18.8 & 7.5 & 10 & 2.2\\
GCT0515 & 326.4$\pm$0.5\tablenotemark{b} & 36.79 & 22.6 & 6.3 & 8 & 9.2\\
GCT0124 & 310.08$\pm$0.10 & 36.74 & 20.1 & 6.6 & 21 & 11.0\\
GCT0182 & 304.53$\pm$0.07 & 33.98 & 11.0 & 7.2 & 25 & 8.2\\
GCT0104 & 280.56$\pm$0.08 & 36.95 & 19.6 & 7.3 & 28 & 10.0\\
GCT0098 & 273.21$\pm$0.05 & 32.76 & 14.8 & 7.2 & 36 & 10.1\\
GCT0175 & 255.3$\pm$0.1 & 35.95 & 12.7 & 7.3 & 15 & 5.3\\
\hline
GCT0614 & 110.01$\pm$0.03 & 44.05 & 32.2 & 7.2 & 16 & 9.7\\
GCT0069 & 75.921$\pm$0.005 & 48.85 & 28.8 & 5.4 & 14 & 17.3\\
GCT0523 & 52.3$\pm$0.2 & 48.34 & 29.8 & 8.1 & 6 & 1.1\\
GCT0370 & 52.266$\pm$0.003 & 44.17 & 31.3 & 5.3 & 14 & 10.3\\

\enddata
\tablecomments{Barycentric elements at the middle of each arc, with formal $1\sigma$ errors.}
\tablenotetext{a}{Range 850--1,700~au, see text.}
\tablenotetext{b}{One position is blended with a fixed source; without it the range is 318--335~au (95\%).}
\end{deluxetable}

Copies of each survey orbit are drawn from the covariance of its fit, with the errors enlarged by a factor of 3, and by 50 for GCT0737 to cover the range of $a$. For each known object I use six copies that start from the MPC orbit with nearly equal velocities. The copies move as massless particles under the Sun and the four giant planets in REBOUND \citep{rein2012}, with the WHFast integrator \citep{rein2015} and a step of 0.59~yr; a copy is dropped if its perihelion falls below 33~au. For GCT0737 I add the Galactic tide, with a density $\rho_0=0.10~M_\odot$~pc$^{-3}$ \citep{holmberg2000} and the Oort constants of \citet{bovy2017}, and random passing stars with the masses and speeds of \citet{rickman2008} and a rate of 19.7 per Myr within 1~pc \citep{bailerjones2018}. Both act as impulses every 200~yr, and each copy meets different stars. These integrations go to the past. They give the range of histories compatible with the present orbit, not the true one.

\section{The Galactic tide}

The vertical tide pulls an object at height $z$ above the Galactic plane with an acceleration $4\pi G\rho_0 z$. Averaged over a very elongated orbit whose long axis points to Galactic latitude $b$, the torque per unit mass is $5\pi G\rho_0 a^2|\sin 2b|$. It changes the angular momentum, $L\simeq(2GMq)^{1/2}$, and leaves $a$ constant \citep{heisler1986}. If the torque keeps its largest value for a time $T$, the vertical tide alone can raise a perihelion from $q_0$ to at most $q_1$, with
\begin{equation}
\sqrt{q_1}-\sqrt{q_0}=\frac{5\pi G\rho_0\,a^2\,T}{\sqrt{2GM}} .\label{eq:lim}
\end{equation}

\begin{figure*}[t]
\centering\includegraphics[width=\textwidth]{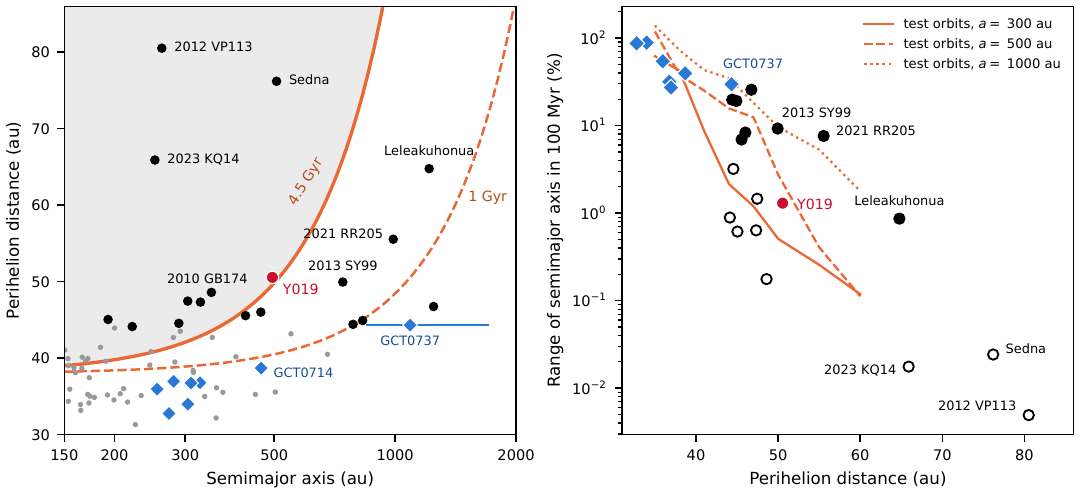}
\caption{Left: known objects with $a>150$~au (gray, $q<44$~au; black, $q>44$~au) and survey objects (blue; the bar is the range of $a$ of GCT0737). The lines are the highest perihelia that the Galactic tide can give to an object that starts at 38~au, at constant $a$, in 1 and 4.5~Gyr. Objects in the shaded region are beyond it. Right: range covered by the semimajor axis in \TC{}~Myr with the planets alone, median of the copies. Open circles are the known objects in the shaded region. The lines are test orbits with $i=15\arcdeg$. The red point is Y019, an object of the survey still under evaluation, not included in the counts.}\label{fig:lim}
\end{figure*}

I take $q_0=38$~au, near the outer edge of the region where Neptune scatters objects strongly. In 4.5~Gyr the tide can then raise a perihelion to 44~au only if $a>360$~au, to 50~au if $a>500$~au, and to 76~au if $a>850$~au (Figure~\ref{fig:lim}, left). Of the 17 known objects with $a>150$~au and $q>44$~au, eight are inside this limit and nine beyond it (11 or 9 beyond it for $q_0=35$ or 40~au).

\begin{figure*}[t]
\centering\includegraphics[width=.95\textwidth]{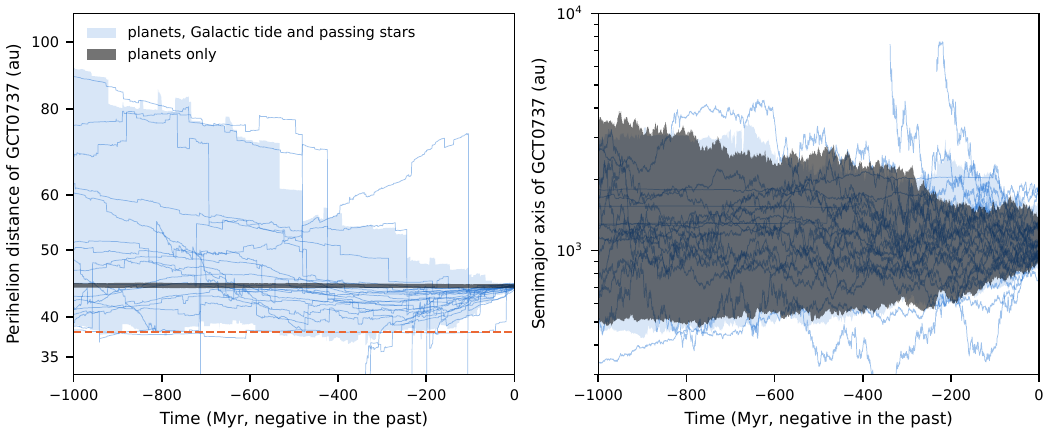}
\caption{Perihelion distance (left) and semimajor axis (right) of the copies of GCT0737 in the past, with the planets alone (gray) and with the Galactic tide and passing stars added (blue). Shaded: 90\% of the copies not dropped. Thin lines: single copies. The dashed line marks a perihelion of 38~au. Vertical steps are close passages of single stars. The spread at time zero is the adopted uncertainty of the orbit.}\label{fig:gal}
\end{figure*}

GCT0737 is well inside the limit for its whole range of $a$. With the planets alone, the semimajor axis of a typical copy covers a range of \DaWz{}\% in \TW{}~Myr, but its perihelion changes by \DqWzMax{}~au at most (Figure~\ref{fig:gal}). The tide is raising it now: in the integrations with the tide and no stars, the median perihelion was \TideRate{}~au lower 100~Myr ago. With the stars added, \NthW{} of \NW{} copies have been below 38~au (\NthT{} of \NT{} with the tide alone). Of the \NW{}, \NdW{} are dropped because the perihelion falls below 33~au, and 90\% of the others end between \QloW{} and \QhiW{}~au. \GalText{}

\section{The reach of Neptune}

Equation~(\ref{eq:lim}) assumes a constant semimajor axis, but Neptune changes $a$ at every perihelion passage, so an object that is now too small for the tide may have been larger before \citep{bannister2017}. Figure~\ref{fig:lim} (right) shows where this can happen. \NepText{}

\section{Resonances with Neptune}

\begin{figure}[t]
\centering\includegraphics[width=\columnwidth]{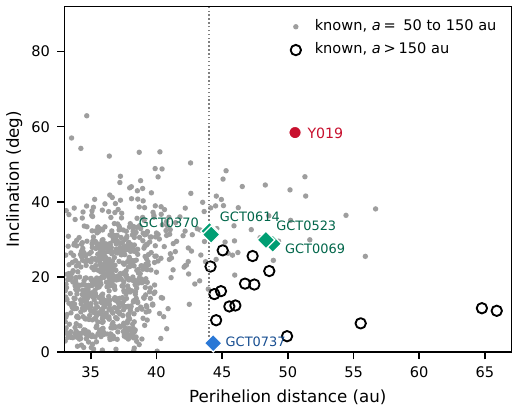}
\caption{Inclination against perihelion distance for the known objects with $50<a<150$~au (gray), the known objects with $a>150$~au and $q>44$~au (open circles; two with $q>70$~au are outside the figure), and the survey objects with $q>44$~au (green, $a<150$~au; blue, GCT0737). Red: Y019, as in Figure~\ref{fig:lim}.}\label{fig:res}
\end{figure}

Closer to Neptune resonances dominate, and they raise the perihelion and the inclination together \citep{gomes2005,sheppard2016}. All \Nhi{} known objects with $50<a<150$~au and $q>44$~au are inclined by more than $20\arcdeg$, against 45\% of the \Nsd{} with $33<q<40$~au (Figure~\ref{fig:res}); the nearest exception, 2014~FN$_{72}$, has $q=43.95$~au and $i=16\fdg8$. Surveys favor low inclinations, so observational bias works against this pattern. The new object GCT0614 shows the mechanism at work: all \NSF{} copies stay at the 7:1 resonance for \TD{}~Myr, while the perihelion of a typical copy moves between \QloSF{} and \QhiSF{}~au and its inclination between \IloSF{} and \IhiSF{} degrees. Beyond 150~au the pattern is gone: only 5 of the 17 known objects with $q>44$~au are above $20\arcdeg$, and GCT0737 is the flattest of all.

\section{Conclusions}

\ConcText{}

\begin{acknowledgments}
I thank Bill Gray for Find\_Orb. I thank Steven Baker and Aditya Tayade (Google) for supporting my use of Gemini in this work. GCT0069 was also reported independently by Joshua Wolk, Will DePue and Luke Farritor, and GCT0124 by Paul Barbaste; the nights of GCT0182 were first linked by Francesco M.\ Giorgi.

This work uses data from the Astro Data Archive at NSF NOIRLab, obtained with the Dark Energy Camera at Cerro Tololo, and from MegaPrime/MegaCam at the Canada-France-Hawaii Telescope, retrieved from the Canadian Astronomy Data Centre. It is based in part on data collected at the Subaru Telescope and obtained from the SMOKA, which is operated by the Astronomy Data Center, National Astronomical Observatory of Japan, and from the HSC data archive system of the same observatory. The images of GCT0737 were taken by the Hyper Suprime-Cam Subaru Strategic Program. I also use data of the ESA mission Gaia and services of the Minor Planet Center.

\emph{Use of AI.} The search and the analysis were carried out by AI agents using OrbitSift and related code under my direction, including Claude (Anthropic) and Gemini (Google), and Claude drafted the text. I decided the questions and the tests, and I am responsible for every number and statement in this paper.
\end{acknowledgments}
\facilities{Blanco (DECam), CFHT (MegaCam), Subaru (HSC)}
\software{OrbitSift \citep{cerati2026orbitsift}, REBOUND \citep{rein2012}, NumPy, Matplotlib}

\end{document}